\documentclass[journal]{IEEEtran}

\usepackage{cite}
\usepackage{booktabs}
\usepackage{tabularx}
\usepackage{array}
\usepackage{makecell}
\usepackage{multirow}
\usepackage{graphicx}
\usepackage{amsmath}
\usepackage{url}
\usepackage{placeins}
\usepackage{textcomp}

\newcolumntype{L}[1]{>{\raggedright\arraybackslash}m{#1}}
\newcolumntype{C}[1]{>{\centering\arraybackslash}m{#1}}
\newcolumntype{Y}{>{\centering\arraybackslash}X}
\newcolumntype{Z}{>{\raggedright\arraybackslash}X}

\newcommand{\tabsup}[1]{%
  \raisebox{0.7ex}{\fontsize{4.0}{4.0}\selectfont #1}%
}

\newcommand{\tabsub}[1]{%
  \raisebox{-0.35ex}{\fontsize{4.0}{4.0}\selectfont #1}%
}

\newcommand{\tablt}{\textless{}}
\newcommand{\tabtimes}{\texttimes{}}

\begin{document}
\title{IEEE 802.15.3-2023-Based THz-OOK PHY Frame Transmission Using a SiN Microcomb}

\author{Ryo~Sugano,~\IEEEmembership{Student~Member,~IEEE,}
        Mantaro~Imamura,
        Atsuro~Shirasaki,
        Soma~Kogure,
        Shun~Fujii,       and~Takasumi~Tanabe,~\IEEEmembership{Senior~Member,~IEEE}
\thanks{R. Sugano, M. Imamura, A. Shirasaki, S. Kogure, T. Tanabe are with the Department of Electronics and Electrical Engineering, Faculty of Science and Technology, Keio University, Yokohama, Kanagawa, 223-8522 Japan e-mail: r.sugano@phot.elec.keio.ac.jp; takasumi@elec.keio.ac.jp.}
\thanks{S. Fujii is with the Department of Physics, Faculty of Science and Technology, Keio University, Yokohama, Kanagawa, 223-8522 Japan}
\thanks{This work has been submitted to the IEEE for possible publication. Copyright may be transferred without notice, after which this version may no longer be accessible.}
}


\markboth{}{}
\maketitle

\begin{abstract}
We demonstrate microcomb-based photonic terahertz (THz) transmission using a THz on-off-keying (THz-OOK) physical-layer (PHY) frame constructed with reference to IEEE 802.15.3-2023. First, a multi-soliton comb generated in a silicon nitride (SiN) microresonator and an integrated silicon microring modulator (MRM) are used for single-channel transmission on CH54 at a PHY service access point (PHY-SAP) data rate of $5.75$~Gb/s. At the receiver, a feed-forward equalizer (FFE) trained only with the PHY preamble and explicit Reed–Solomon (RS) FEC decoding are applied, and reception is evaluated on a frame-by-frame basis. We then combine a soliton-crystal comb having strong lines spaced by $599.12$~GHz, corresponding to twice the resonator free spectral range (FSR), with a tunable auxiliary semiconductor laser and two Mach–Zehnder modulators (MZMs) to demonstrate simultaneous transmission on CH43 and CH44 at $2.87$~Gb/s per channel ($5.75$~Gb/s aggregate). Complete post-FEC frame recovery was achieved in the single-channel link at selected photocurrents and, for one soliton-crystal state, simultaneously on both channels of the dual-channel link over the evaluated conditions. These results demonstrate that microcomb-based photonic THz transmitters can support standard-oriented PHY-frame transmission, recovery, and explicit FEC evaluation in both integrated single-channel and simultaneous dual-channel configurations.
\end{abstract}

\begin{IEEEkeywords}
Forward error correction, IEEE 802.15 Standard, Microcombs, On-off keying, Photonic integrated circuits, Terahertz communications
\end{IEEEkeywords}

\IEEEpeerreviewmaketitle

\section{Introduction}

\IEEEPARstart{D}riven by the continuous growth of wireless data traffic, the terahertz (THz) band has attracted substantial interest as a candidate for future ultra-high-speed wireless communications because it provides spectral resources well beyond the millimeter-wave bands~\cite{THzCommun1,THzCommun2,THzCommun3}. Frequencies above $100$~GHz can support modulation bandwidths of several tens of gigahertz, making applications such as intra-data-center wireless interconnects and fixed wireless access attractive. Electronic THz sources and front ends, however, remain constrained by output power, operating bandwidth, and frequency tunability. Photonic THz generation offers a complementary approach: two optical waves whose frequency difference lies in the THz range can be photomixed in a uni-traveling-carrier photodiode (UTC-PD), transferring the wide tunability of the optical domain to the generated THz carrier~\cite{UTCPD1}. Photonic wireless links operating in the $200–400$~GHz range have consequently demonstrated data rates beyond 100 Gb/s and higher-order modulation formats~\cite{THzphotocommun1,THzphotocommun2}.

Microcombs are optical frequency combs (OFCs) generated in microresonators and consist of many evenly spaced optical frequency components, making them particularly attractive for compact and multichannel photonic THz transmitters~\cite{THzmicrocomb}. Dissipative Kerr soliton and soliton-crystal microcombs have been applied to optical communications, microwave photonics, and THz generation~\cite{microcomb_app_baseband,microcomb_app_RF,microcomb_app_sense}, and photomixing a selected pair of comb lines directly produces a carrier at their difference frequency. Previous microcomb-based THz demonstrations include quadrature amplitude modulation (QAM) transmission in the $300$~GHz band~\cite{Tetsumoto_THzmicrocomb}, direct-detection OOK transmission at $560$~GHz~\cite{THzmicrocomb_OOK}, and high-speed transmission using semiconductor lasers injection-locked to a microcomb~\cite{Fang_THzmicrocomb}. More recently, native-FSR multi-soliton microcombs have also been investigated for $300$~GHz transmission, showing that multi-soliton states can be used directly as THz photomixing sources~\cite{THzmicrocomb_mantaro}. In many of these demonstrations, data modulation is performed with an external Mach–Zehnder or in-phase/quadrature (IQ) modulator. Integrated silicon microring modulators have also been used in W-band wireless links~\cite{WbandMRM}, while multichannel fiber-optic transmitters combining microcombs and integrated silicon photonic modulators have been demonstrated~\cite{PICsCommun}. Recent studies have further demonstrated photonic-integrated THz transmitters and transceivers using monolithic dual-laser sources and ultrabroadband integrated electro-optic/optoelectronic platforms~\cite{THzPICs1,THzPICs2,THzPICs3}. These developments establish photonic integrated circuits (PICs) as a promising platform for compact photonic wireless and THz systems. Building on our previous optical WDM demonstration combining a SiN microcomb with integrated silicon modulation~\cite{JLT_sugano}, such an architecture provides a promising route toward compact, frequency-scalable photonic THz transmitters.

Photonic THz links have conventionally been assessed using waveform-level metrics such as bit error rate (BER), error vector magnitude (EVM), Q factor, or margin relative to a forward error correction (FEC) threshold, often using a continuous pseudorandom bit sequence (PRBS). These metrics are essential for characterizing physical-layer signal quality, but they do not directly determine whether a complete physical layer (PHY) frame can be synchronized, decoded, checked for header validity, corrected by FEC, and verified for payload integrity.

IEEE 802.15.3d-2017 introduced THz single-carrier (THz-SC) and THz-OOK PHYs for the $252-325$~GHz band~\cite{Protocol3d,Protocol3d_review}. The standard defines channel bandwidths ranging from $2.16$ to $69.12$~GHz. These specifications were subsequently consolidated into IEEE 802.15.3-2023, which extends the THz channel plan to $450$~GHz~\cite{Protocol2023}. Prior IEEE 802.15.3-related demonstrations have addressed channelized THz transmission, waveform generation evaluated against the prescribed spectral mask, and a real-time PHY/medium-access-control (MAC) modem implementing IEEE 802.15.3-2023 functionality ~\cite{3d_compliant,2023previous}. Photonic THz transmission using multiple channels compatible with the 802.15.3d channelization has also been reported~\cite{Protocol_channelization}. In contrast, the combination of a microcomb-based photonic THz link with an actually transmitted standard-referenced PHY frame and complete receive-chain evaluation from frame synchronization through explicit FEC decoding to payload-integrity verification remains scarcely explored.

In this work, we combine a microcomb-based photonic THz transmitter architecture with PHY-frame-level transmission and receiver processing referenced to IEEE 802.15.3-2023. First, single-channel transmission on channel 54 (CH54) is performed using a multi-soliton comb generated in a SiN microresonator and an integrated silicon MRM, emphasizing the potential for photonic integration. At the receiver, a feed-forward equalizer (FFE) uses the implemented PHY preamble as a known training sequence, and the RS(240,224) code specified in the THz-OOK PHY is explicitly decoded so that the evaluation extends beyond BER to frame-level recovery. The FFE does not modify the transmitted PHY frame and requires no additional training field; its effect is therefore assessed as a receiver-side implementation option that can alter the margin available to the FEC decoder. We then combine a SiN soliton-crystal comb with a tunable auxiliary semiconductor laser to generate two THz carriers and demonstrate simultaneous transmission on channels 43 and 44 (CH43 and CH44) using two lithium-niobate (LN) MZMs. The frame-recovery outcome is evaluated for each channel and for simultaneous recovery of both channels, thereby examining scalability toward frequency-multiplexed PHY-frame transmission.

The remainder of this paper is organized as follows. Section~\ref{sec2} describes the IEEE 802.15.3-2023-based PHY frame and the offline receiver processing. Section~\ref{sec3} presents the single-channel THz link using a multi-soliton microcomb and a silicon MRM, including device characterization and transmission results. Section~\ref{sec4} presents the soliton-crystal/auxiliary-laser dual-channel architecture and its transmission characteristics. Section~\ref{sec5} discusses the results in the context of prior photonic THz and IEEE 802.15.3-related work, and Section~\ref{sec6} concludes the paper.

\section{IEEE 802.15.3-2023-Based THz-OOK PHY Frame and Receiver Processing}
\label{sec2}
\subsection{PHY Frame Construction}

\begin{figure*}[!t]
    \begin{center}
    \includegraphics[width=180mm]{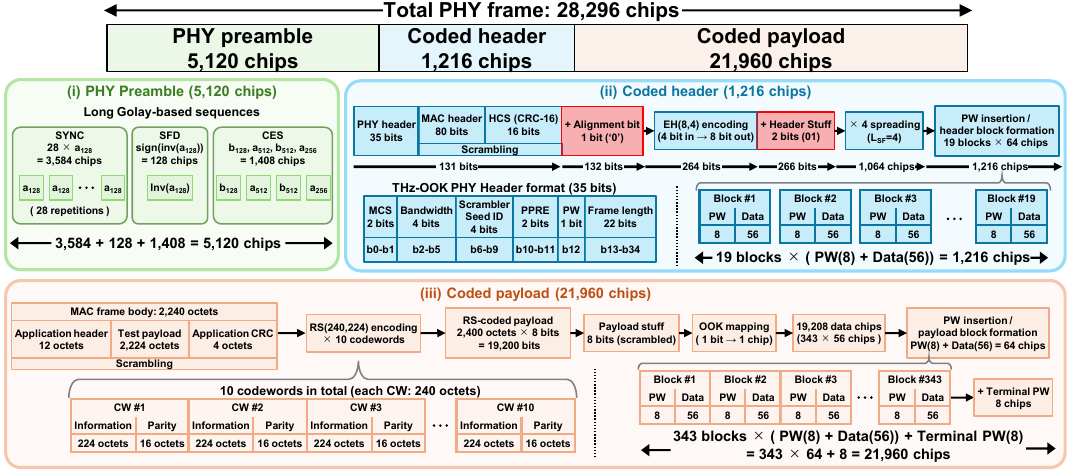}
    \end{center}
    \caption{Implemented IEEE 802.15.3-2023-based THz-OOK PHY frame. The frame comprises a PHY preamble, coded header, and coded payload. Red-outlined fields highlight implementation-level choices requiring clarification in this work: the implementation-specific 1-bit zero-alignment bit before EH(8,4) encoding and the adopted 2-bit header-stuff sequence (“01”); see Sec.~\ref{sec2}-A. The total PHY-frame length is 28296 chips.
    }
    \label{fig1}
\end{figure*}
In this work, the PHY frame shown in Fig.~\ref{fig1} was constructed with reference to the THz-OOK PHY specified in IEEE 802.15.3-2023. Following the notation of the standard, lengths after modulation are expressed in chips, whereas data-field lengths such as the MAC frame body are expressed in octets. The implemented frame consists of a 5120-chip PHY preamble, a 1216-chip coded header, and a 21960-chip coded payload, giving a total length of 28296 chips. The PHY preamble is constructed from Golay complementary sequences~\cite{Golay} and comprises the SYNC, start-frame delimiter (SFD), and channel-estimation sequence (CES) fields defined by the standard.

\begin{table}[t]
\caption{IEEE 802.15.3-2023-based THz-OOK PHY parameters used for the MRM and MZM links, including the corresponding standard references and the distinction between standard-defined and implementation-selected parameters.}
\label{tab:phy_param}
\centering
\scriptsize
\setlength{\tabcolsep}{3.5pt}
\renewcommand{\arraystretch}{1.25}
\begin{tabularx}{\columnwidth}{
    @{\hspace{3pt}}
    L{2.15cm}
    C{1.65cm}
    C{1.75cm}
    L{1.35cm} 
    C{0.50cm}
    @{\hspace{5pt}}
}
\hline
\textbf{Parameter}
&
\textbf{MRM link}
&
\textbf{MZM link}
&
\textbf{IEEE ref.}
&
\textbf{Type}
\\
\hline

PHY mode
& \multicolumn{2}{c}{THz-OOK}
& Cl.~14.3
& P
\\

Nominal RF channel
& CH54
& CH43 / CH44
& Tbl.~14-1
& P
\\

Nominal center frequency (GHz)
& 300.24 
& 298.08 / 302.40 
& Tbl.~14-1
& D
\\

Channel bandwidth
& 8.64 GHz
& 4.32 GHz/ch.
& Tbl.~14-1
& D
\\

Chip rate (Gchip/s)
& 7.04 
& 3.52/ch.
& Cl.~14.3.3.1, Tbl.~14-8
& D
\\

\makecell[l]{PHY-SAP data\\rate (Gb/s)}
& 5.75 
& 2.87/ch.
& Tbl.~14-15
& D
\\

MCS
& \multicolumn{2}{c}{MCS 0}
& Tbl.~14-15, Tbl.~14-18
& P
\\

PHY preamble
& \multicolumn{2}{c}{Long, 5120 chips}
& Cl.~13.2.4.2
& E
\\

PHY header
& \multicolumn{2}{c}{35-bit format}
& Fig.~14-7
& S
\\

Header protection
& \multicolumn{2}{c}{HCS (CRC-16) + EH(8,4)}
& Cl.~13.2.4.3.3; Cl.~13.2.4.3.4
& S
\\

Header stuff
& \multicolumn{2}{c}{2 bits ("01")*}
& Cl. 13.2.3.7, Tbl. 13-7; See Sec.~\ref{sec2}-A
& S
\\

Payload data pattern
& \multicolumn{2}{c}{Deterministic test payload}
& -- 
& E
\\

Payload FEC
& \multicolumn{2}{c}{RS(240,224), t=8}
& Cl.~14.3.3.3
& S
\\

\makecell[l]{Frame length\\(MAC frame body)}
& \multicolumn{2}{c}{2240 octets per channel}
& Cl.~14.3.4.2, Fig.~14-7
& E
\\

Pilot insertion
&
\multicolumn{2}{c}{
\makecell[c]{PW field = 1 (8-chip PW)\\PPRE = 0}
}
& Cl.~14.3.3.4; Cl.~14.3.4.4--14.3.4.5
& P
\\

\hline

\multicolumn{5}{@{}p{\columnwidth}@{}}{%
Cl., Tbl., and Fig. denote clause, table, and figure numbers in IEEE Std 802.15.3-2023. For the PHY preamble, the long-preamble format itself is defined in IEEE 802.15.3-2023; its fixed use in the present offline implementation is categorized as experiment-specific because run-time preamble selection or negotiation was not implemented.
* The 2-bit “01” header-stuff sequence follows Cl. 13.2.3.7 and Tbl. 13-7 of IEEE 802.15.3-2023; the inconsistency with Tbl. 14-16 is discussed in Sec.~\ref{sec2}-A.
\textit{S}: specified by the standard;
\textit{P}: selected from standardized options;
\textit{D}: derived from selected standardized parameters;
\textit{E}: experiment-specific. For type E parameters, the IEEE reference indicates the definition of the parameter, not a standardized numerical value. MCS: modulation and coding scheme; HCS: header check sequence; CRC: cyclic redundancy check; EH: extended Hamming; FEC: forward error correction; RS: Reed–Solomon; PW: pilot word; PPRE: pilot preamble; PHY-SAP: PHY service access point.
}
\end{tabularx}
\end{table}

The coded header follows the IEEE 802.15.3-2023 common PHY-header construction. A 35-bit PHY header, an 80-bit MAC header, and a 16-bit header check sequence (HCS) form a 131-bit sequence before extended-Hamming (EH) encoding. The MAC header and HCS were scrambled using the PRBS-based whitening procedure defined in the standard.

The header FEC operates on 4-bit input sequences. Because the resulting 131-bit header sequence is not an integer multiple of four, one zero-alignment bit was appended in the present implementation to obtain 132 bits before EH(8,4) encoding. This alignment bit is an implementation-specific addition and is not a field defined by IEEE 802.15.3-2023. EH(8,4) encoding then expands the sequence to 264 bits.

The subsequent header-stuff specification contains an apparent inconsistency in IEEE 802.15.3-2023. Table 14-16 lists \(L_{\mathrm{STUFF}}=40\) for the THz-OOK header, whereas Table 13-7 specifies \(L_{\mathrm{STUFF}}=2\), and Clause 13.2.3.7 states that “the bit pattern of the header stuff bits shall be set to 01”~\cite{Protocol2023}. We therefore adopted the 2-bit “01” sequence. This choice gives 266 coded header bits, which is also consistent with the nineteen occupied 14-bit blocks specified for the THz-OOK header (\(19\times14=266\)). Spreading and insertion of the 8-chip pilot word (PW) then form the 64-chip header blocks.
The coded payload contains a 2240-octet MAC frame body composed of a 12-octet application header, a 2224-octet test payload, and a 4-octet application cyclic redundancy check (CRC). After scrambling, the MAC frame body was encoded into ten codewords using the Reed–Solomon RS(240,224) code specified by IEEE 802.15.3-2023. Each codeword contains 224 information octets and 16 parity octets and corrects up to $t = 8$ erroneous byte symbols. Eight stuff bits were subsequently appended for block alignment. These bits were initialized to zero, scrambled using the continuation of the PRBS sequence used for the MAC frame body, and then OOK-mapped. PWs were inserted to form the payload blocks, and a terminal PW completed the coded payload. Table I summarizes the implementation parameters for the MRM and MZM experiments and the corresponding clauses of IEEE 802.15.3-2023. The chip rate in Table I denotes the transmitted chip-sequence rate and is distinct from the payload bit rate at the PHY service access point (PHY-SAP).

\subsection{Receiver DSP and Frame Recovery}

\begin{figure*}[!t]
    \begin{center}
    \includegraphics[width=180mm]{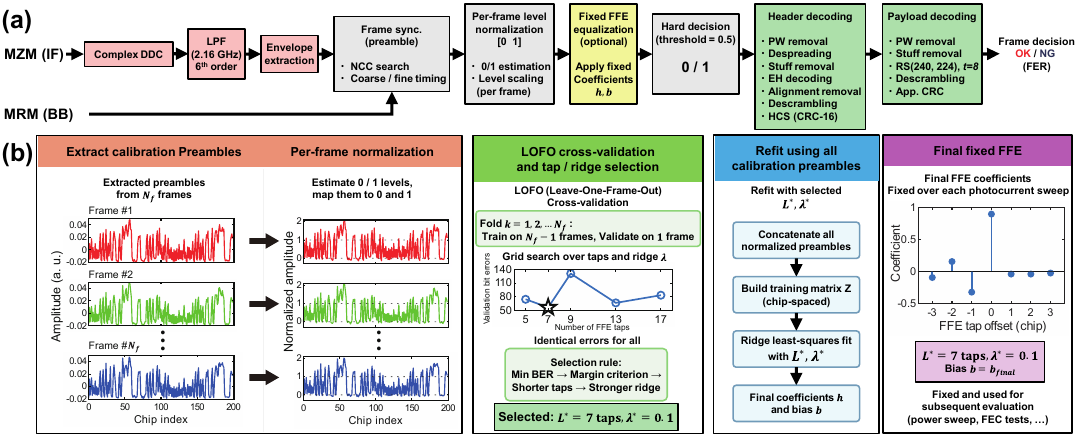}
    \end{center}
    \caption{Offline receiver DSP and frame-recovery procedure. (a) Processing flows for the MRM/SBD direct-detection link and the MZM/heterodyne dual-channel link, including preamble-based synchronization, optional FFE, hard decision, and decoding. In the MZM path, complex DDC is followed by a sixth-order Butterworth low-pass filter with a $2.16$~GHz cutoff. (b) Preamble-only FFE calibration using leave-one-frame-out cross-validation. The tap-number/ridge-selection result shown here is a representative example. A separate calibration was performed for each independently evaluated transmission condition, and the resulting coefficient vector was kept fixed over the corresponding photocurrent sweep.}
    \label{fig2}
\end{figure*}

Figure~\ref{fig2} summarizes the digital signal processing (DSP) performed at the receiver; all processing was carried out offline. In the MRM link, a Schottky-barrier diode (SBD) provides incoherent direct detection and directly recovers a baseband waveform, so no digital frequency translation is required. In the MZM link, CH43 and CH44 are coherently heterodyne-downconverted by the THz mixer to intermediate frequencies (IFs) of $7.00$ and $11.32$~GHz, respectively. Each channel is then translated to baseband by digital downconversion (DDC) and isolated with a sixth-order Butterworth low-pass filter having a $2.16$~GHz cutoff. Frame detection is performed using the known PHY preamble. Coarse and fine timing searches based on normalized cross-correlation (NCC) are used to identify the complete-frame start before preamble-based amplitude normalization and optional FFE processing. The coarse search was performed after resampling to the chip rate, whereas the fine timing search and subsequent chip sampling were performed on the original sampled waveform using linear interpolation.

The FFE is not a PHY-frame element specified in IEEE 802.15.3-2023, but rather receiver-side DSP added in this experiment. The tap number and ridge-regularization parameter were selected using leave-one-frame-out cross-validation over multiple known PHY preambles acquired at the highest-photocurrent calibration condition. For each candidate setting, one frame preamble was withheld for validation and the FFE coefficients were estimated from the remaining preambles; this was repeated for every frame. Candidate settings were ranked first by cross-validated preamble BER and, when the BER was identical, by validation margin, shorter tap length, and stronger ridge regularization in that order. After the tap number and ridge parameter had been selected, one coefficient vector was refitted using all calibration preambles. This calibration was performed once for each comb-state/channel configuration at the highest photocurrent used for calibration, and the resulting coefficient vector was applied without modification to all other photocurrent points measured with the same comb state and modulator configuration. Payload bits, RS-decoder output, CRC outcome, and FER were excluded from both FFE selection and training. The procedure is summarized in Fig.~\ref{fig2}(b). After hard decision, the header was corrected and decoded through the EH/HCS chain, followed by RS decoding and payload-integrity evaluation.

The FFE and FEC were treated as complementary receiver functions: the FFE reduces deterministic waveform distortion and intersymbol interference (ISI), whereas FEC corrects residual symbol errors after equalization. Four processing modes were therefore compared: raw, FFE-only, FEC-only, and FFE+FEC. Final frame-recovery performance was quantified by the post-FEC FER. Candidates at the ends of an oscilloscope record were excluded whenever the full PHY frame was not captured, so the FER was calculated only from completely acquired frames. Because the evaluation used 12 complete frames per condition for the single-channel link and five for the dual-channel link, the corresponding empirical FER granularity was $1/12$ and $1/5$, respectively; these measurements are therefore intended to demonstrate frame recovery rather than to establish a low-FER statistical bound.

\section{Single-channel THz Transmission using A Silicon MRM}
\label{sec3}

\subsection{Si MRM Characterization}
\begin{figure}[!tb]
    \begin{center}
    \includegraphics[width=90mm]{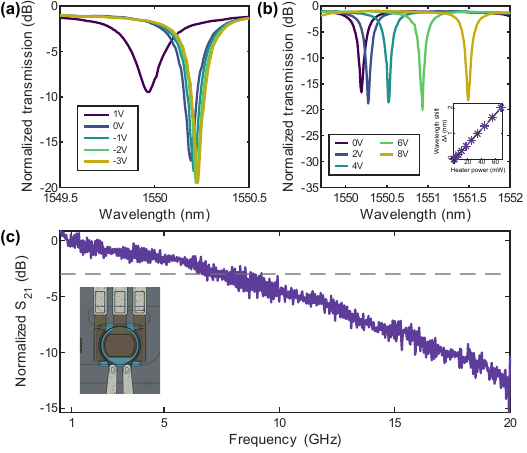}
    \end{center}
    \caption{Characterization of the Si MRM used in the single-channel THz link. (a) DC-bias-dependent resonance-wavelength shift and static extinction ratio, (b) heater-induced resonance tuning with heater efficiency in the inset, and (c) normalized E/O $S_{21}$ response with a device micrograph in the inset.}
    \label{fig3}
\end{figure}

To examine the photonic-integration aspect of the THz transmitter, the silicon MRM used in the single-channel link was characterized before transmission. The device uses carrier-depletion modulation in a reverse-biased p–n junction to shift its resonance and thereby provide wavelength-selective intensity modulation~\cite{MRM_previous1,MRM_previous2}. A TiN heater is integrated with the modulation junction for thermal resonance tuning. The device is shown in the inset of Fig.~\ref{fig3}(c); it was fabricated using the AMF's silicon-photonics process. The ring has a free spectral range (FSR) of $248.8$~GHz, intentionally noncommensurate with the approximately $299.56$~GHz spacing of the microcomb used below, which reduces the likelihood that multiple selected comb lines simultaneously coincide with MRM resonances. Figure~\ref{fig3} summarizes the measured DC tuning, heater tuning, and electro-optic (E/O) frequency response.

Figure~\ref{fig3}(a) shows the resonance shift under DC bias. Reverse bias was used for the transmission experiment; the measured modulation efficiency was $13.83$ pm/V, and the DC extinction ratio at a peak-to-peak drive voltage $V_{\mathrm{pp}} = 2.0$ V was $9.4$~dB. These values characterize the static resonance tuning and modulation contrast. The effective extinction ratio under multi-gigabit modulation was not inferred from the DC value because it also depends on the RF delivery network and the frequency-dependent response of the MRM. The loaded Q factor at $0$~V was $8.46 \times 10^3$.

Figure~\ref{fig3}(b) shows thermal resonance tuning by the TiN heater. Applied heater power changes the silicon-waveguide refractive index through the thermo-optic effect and shifts the resonance toward longer wavelengths. A heater voltage of $10$ V produced approximately one MRM FSR of tuning (about $2$ nm), while the inset gives a heater efficiency of $29.53$ pm/mW. This tuning range allowed the MRM resonance to be aligned with a selected comb line over approximately one FSR.

Figure~\ref{fig3}(c) shows the normalized E/O $S_{21}$ response. The measured $3$-dB E/O bandwidth was $7.45$~GHz, covering the principal electrical frequency range required for the $7.04$~Gchip/s OOK experiment. These characterization results were used to determine the resonance, heater, and drive conditions for the THz transmission measurements described below.

\subsection{THz Transmission System}

\begin{figure*}[!t]
    \begin{center}
    \includegraphics[width=180mm]{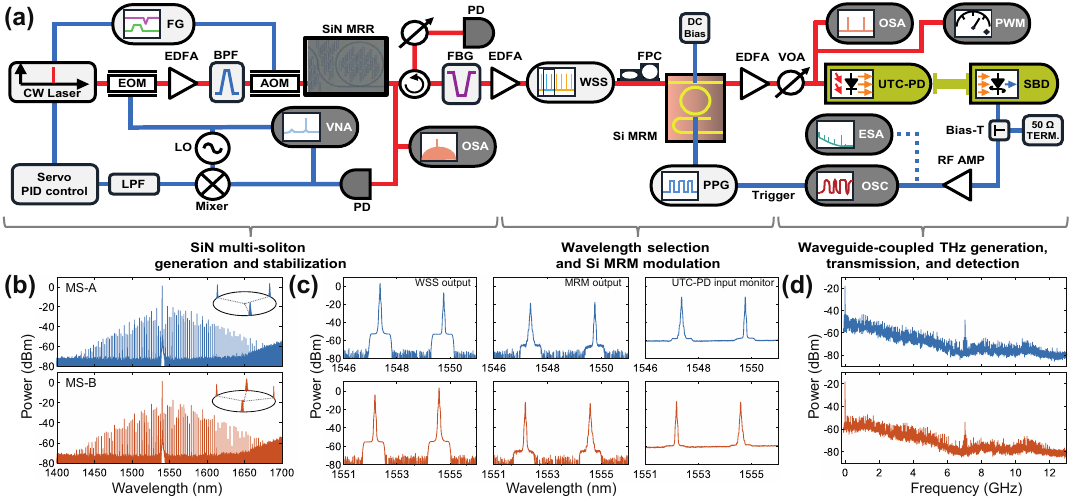}
    \end{center}
    \caption{Experimental setup and spectra for the single-channel multi-soliton/Si-MRM THz link. (a) Multi-soliton generation, Si-MRM modulation, UTC-PD photomixing, and incoherent SBD reception. EOM: electro-optic modulator; EDFA: erbium-doped fiber amplifier; BPF: bandpass filter; AOM: acousto-optic modulator; FBG: fiber Bragg grating; FG: function generator; LO: local oscillator; VNA: vector network analyzer; LPF: low-pass filter; PD: photodetector; OSA: optical spectrum analyzer; WSS: wavelength-selective switch; FPC: fiber polarization controller; VOA: variable optical attenuator; PWM: power meter; PPG: pulse pattern generator; OSC: oscilloscope. (b) Optical spectra of the three-soliton state MS-A and four-soliton state MS-B, with solitons at azimuthal positions [$0{}^\circ$~$112.71{}^\circ$~$-130.12^\circ$] and [$0{}^\circ$~$65.06{}^\circ$~$-117.11{}^\circ$~$132.12{}^\circ$], respectively. Insets schematically illustrate the corresponding soliton arrangements. (c) Selected optical spectra at the WSS output, after modulation/power balancing, and at the UTC-PD input. (d) Receiver-side baseband electrical spectrum after SBD detection, shown together with the IEEE 802.15.3-2023 THz-OOK spectral mask in frequency-offset coordinates for qualitative comparison. The measured trace includes the THz-link and receiver responses and is therefore not used to establish transmitter spectral-mask compliance.}
    \label{fig4}
\end{figure*}

Two comb lines were selected from a multi-soliton microcomb, one line was modulated by the Si MRM, and their photomixing generated the THz carrier used for CH54. Figure~\ref{fig4}(a) shows the experimental setup combining the microcomb source, Si MRM, UTC-PD, and THz receiver. Because the two optical lines were separated by one resonator FSR, the generated carrier was approximately $299.56$~GHz. The nominal center frequency of CH54 in IEEE 802.15.3-2023 is $300.24$~GHz, so the experimental carrier was $0.68$~GHz below the nominal center but remained within the $295.92$–$304.56$~GHz CH54 band\cite{Protocol2023}. The generated THz signal was recovered by incoherent direct detection with an SBD(ZBD-F20, Virginia Diodes, Inc.). The THz link was waveguide-coupled without a free-space propagation section; accordingly, wireless transmission distance was not evaluated in the present experiment.

The SiN soliton microcomb was generated using the power-kicking technique\cite{PK} and stabilized by combining a thermoelectric cooler (TEC) set to $23^\circ$C with Pound–Drever–Hall (PDH) locking\cite{PDH1,PDH2}. The pump wavelength was $1540.23$~nm. After amplification to approximately $1$~W by an erbium-doped fiber amplifier (EDFA), an acousto-optic modulator (AOM) was used for power kicking into the soliton state, while the PDH error signal was fed back to the pump-laser detuning for long-term stabilization. The Ligentec-fabricated SiN resonator had an FSR of $299.56$~GHz and a Q factor of $1.5 \times 10^6$. Two multi-soliton states were evaluated using the same THz-link setup. Their spectra are shown in Fig.~\ref{fig4}(b): MS-A contains three solitons at azimuthal positions [$0{}^\circ$~$112.71{}^\circ$~$-130.12^\circ$], whereas MS-B contains four solitons at [$0{}^\circ$~$65.06{}^\circ$~$-117.11{}^\circ$~$132.12{}^\circ$]. After pump rejection with a fiber Bragg grating (FBG), the comb was amplified and two strong C-band lines were selected with a wavelength-selective switch (WSS). The left panel of Fig.~\ref{fig4}(c) shows the WSS-output spectrum. The selected wavelengths differed between MS-A and MS-B, and the power of the line to be modulated was adjusted to approximately $3$ dBm at the WSS output.

The CH54 PHY-frame waveform was applied to the MRM through an RF probe with $V_{\mathrm{pp}} = 2.0$~V and a DC bias of $-1.2$~V. For each multi-soliton state, the higher-power selected line was modulated. The optical powers of the modulated data line and the unmodulated reference line were then adjusted to be approximately equal after accounting for the MRM insertion loss (Fig.~\ref{fig4}(c), center), reducing large photomixing-efficiency changes caused simply by optical line-power imbalance. After EDFA amplification, a variable optical attenuator (VOA) controlled the optical power incident on the UTC-PD (IOD-PMJ-13001, NTT Innovative Devices) and hence the photocurrent. The right panel of Fig.~\ref{fig4}(c) shows the monitored UTC-PD-input spectrum at $4$ mA. The SBD output was acquired with an oscilloscope (OSC) for frame processing or an electrical spectrum analyzer (ESA) for spectral characterization. The PPG provided a trigger to the oscilloscope for stable waveform acquisition; this trigger was not used for PHY-frame detection or timing determination in the receiver DSP. Fig.~\ref{fig4}(d) shows the receiver-side baseband electrical spectrum after SBD detection. For qualitative comparison, the IEEE 802.15.3-2023 THz-OOK mask is shown in frequency-offset coordinates. Because the trace includes the THz-link and receiver responses, this comparison is not used to establish transmitter spectral-mask compliance. In addition, narrow spurious components were observed near the frequency offset corresponding to the $7.04$~Gchip/s chip rate.

\subsection{Single-Channel Transmission Results}

\begin{figure}[!t]
    \begin{center}
    \includegraphics[width=90mm]{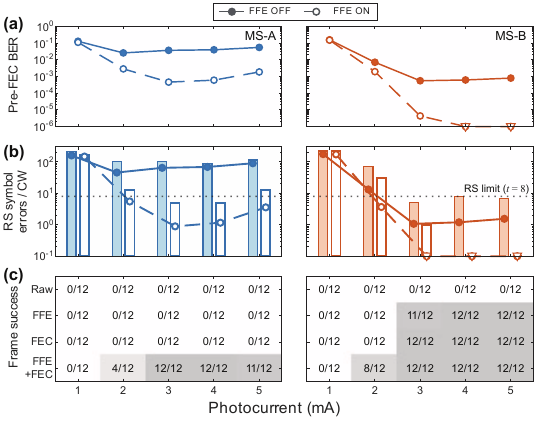}
    \end{center}
    \caption{Single-channel transmission results for MS-A (left) and MS-B (right) as a function of photocurrent. (a) pre-FEC BER with FFE OFF and ON. Downward triangles indicate zero observed pre-FEC bit errors. (b) pre-FEC RS byte-symbol errors per codeword; grouped bars show the maximum over all evaluated frames and codewords at each photocurrent, overlaid lines show the arithmetic mean over all individual codewords, and the dotted line denotes the RS(240,224) correction capability $t = 8$. (c) successful frames out of $12$ for raw, FFE-only, FEC-only, and FFE+FEC processing.}
    \label{fig5}
\end{figure}
The DSP in Fig.~\ref{fig2} was applied to $12$ complete frames at each photocurrent. Equalization was first assessed from the pre-FEC BER with the FFE OFF and ON. Because RS decoding depends on the distribution of erroneous byte symbols among codewords rather than on BER alone, the RS byte-symbol errors per codeword were also evaluated before FEC. Figure~\ref{fig5} summarizes the single-channel transmission performance of MS-A (left) and MS-B (right) as a function of the received photocurrent under raw, FFE-only, FEC-only, and FFE+FEC processing. The bars in the RS-error row show the maximum error count over all evaluated frames and codewords at each photocurrent, whereas the overlaid lines show the arithmetic mean over all individual codewords. The dotted reference at $t = 8$ marks the correction capability of RS(240,224); the maximum value therefore indicates whether every evaluated codeword remains within the nominal correction radius, while the mean indicates the typical error loading. Actual RS decoding and frame-integrity verification were then performed to determine the post-FEC FER. Where pre-FEC errors were present, the FFE reduced both BER and RS error counts. Complete frame recovery was achieved under selected photocurrent conditions after explicit RS decoding.

The received OOK polarity was inverted between MS-A and MS-B, indicating different effective MRM operating conditions. To examine the corresponding waveform differences, the $12$ detected PHY frames at each photocurrent were synchronized and analyzed in the frequency domain using Welch's method\cite{welch1967}. The frame-averaged waveform was treated as the repeatable signal component, and the deviation of each frame from that average was used as a frame-to-frame residual. The power spectral densities (PSDs) of these components were integrated from $0.2$ to $6$~GHz, and their ratio was used as an empirical signal-to-noise ratio (SNR). The residual contains all nonrepeatable frame-to-frame components and is not interpreted as thermal-noise power alone. This band captures a broad portion of the data-bearing spectrum while excluding the near-DC component and the narrow deterministic spur near the $7.04$~GHz chip rate. The same integration band was used for both comb states, and the resulting empirical SNR is therefore used only for their relative comparison.

MS-A exhibited poorer transmission performance than MS-B and benefited more strongly from FFE equalization, even though its integrated signal power was $1.49–2.73$ dB higher than that of MS-B at every photocurrent from $1$ to $5$ mA. The empirical SNR was likewise $0.84–2.38$ dB higher for MS-A. The degradation of MS-A therefore cannot be explained by a simple deficit in received signal power or broadband SNR. Consistently, the MS-A-minus-MS-B residual-power difference was approximately 0 dB at $1–2$ mA and remained only $0.88–1.47$ dB at $3–5$ mA, whereas the signal component remained stronger for MS-A throughout the sweep.

The received spectral shape, however, differed systematically between the two states; the higher-frequency components were relatively weaker for MS-A. At 1 mA, both states exhibited lower preamble NCC values, with MS-B showing a lower NCC than MS-A. From 2 to 5 mA, however, MS-B consistently exhibited higher mean absolute NCC values ($0.927–0.942$) than MS-A ($0.871–0.902$). These observations suggest that the poorer MS-A performance is more closely associated with frequency-dependent waveform distortion than with random-noise power and are consistent with the experimentally observed benefit of the FFE for MS-A.

The E/O frequency response of an MRM is known to depend on laser-to-resonance detuning, including changes in frequency peaking and effective bandwidth~\cite{MRM_freq1,MRM_freq2}. Operation on opposite sides of a resonance is also consistent with inversion of the modulation polarity. Taken together, the polarity reversal, spectral-shape difference, and NCC difference observed here are consistent with, but do not establish, different effective MRM operating points for MS-A and MS-B. A detuning-dependent E/O response may therefore have contributed to the transmission difference. Because the resonance detuning during transmission was not measured directly, no quantitative attribution to this mechanism is made; a dedicated measurement of the in-operation resonance detuning and E/O response would be required to isolate its contribution.

\section{Soliton-Crystal-Based Dual-Channel THz Transmission}
\label{sec4}
\subsection{Dual-Channel Experimental Setup}
\begin{figure*}[!t]
    \begin{center}
    \includegraphics[width=180mm]{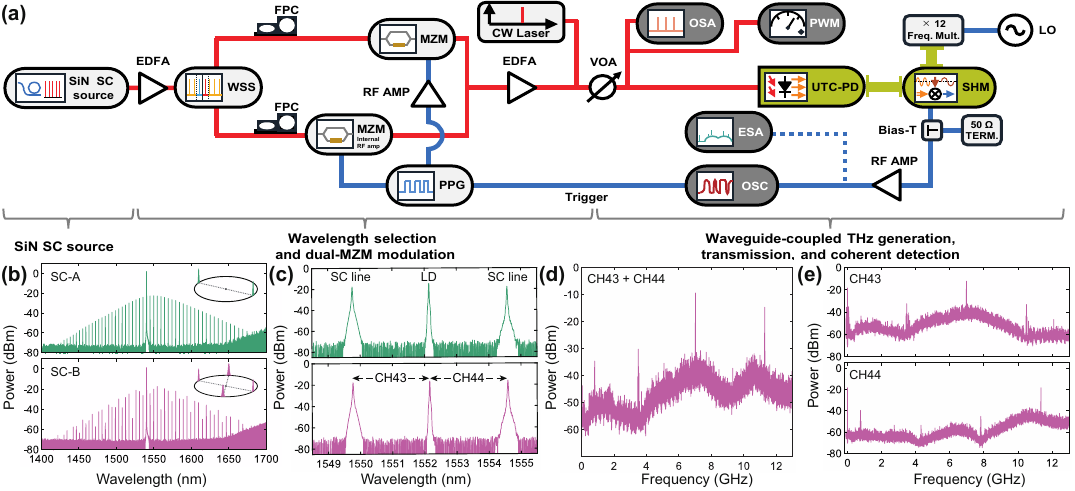}
    \end{center}
    \caption{Experimental setup and optical/electrical spectra for soliton-crystal-based dual-channel THz transmission. (a) Soliton-crystal source, two independently driven LN MZMs, shared tunable auxiliary LD, UTC-PD photomixing, and coherent heterodyne receiver. (b) Optical spectra of the 2-PSC (SC-A) and dual 2-PSC (SC-B), with solitons at azimuthal positions [$0{}^\circ$~$180{}^\circ$] and [$0{}^\circ$~$65.34{}^\circ$~$180{}^\circ$~$245.34{}^\circ$], respectively. Insets schematically illustrate the corresponding soliton arrangements. (c) Two selected soliton-crystal lines and the auxiliary LD used to generate CH43 and CH44. The experimental carrier frequencies are approximately $297.40$~and $301.72$~GHz, respectively, each $0.68$~GHz below the corresponding nominal channel center. (d) Simultaneous dual-channel and (e) single-channel downconverted electrical spectra. The center-peak exclusion used for Table~\ref{tab:dual_channel_spectral} is applied only to the quantitative PSD metrics, not to the displayed spectral traces.}
    \label{fig6}
\end{figure*}

To examine scalability toward frequency multiplexing, simultaneous two-channel transmission was performed using a soliton-crystal microcomb, a shared tunable laser diode (LD), and two MZMs. Spectral interference among multiple solitons can enhance selected comb lines at integer multiples of the resonator FSR. The same SiN chip and stabilization setup as in Section III were used, with only the soliton state changed between measurements. Figure~\ref{fig6}(b) shows the two states. SC-A is a conventional two-soliton perfect soliton crystal (2-PSC), whereas SC-B can be regarded as a dual 2-PSC state formed by two 2-PSC patterns with a relative azimuthal offset of $65.34{}^\circ$. Both states provide strong comb lines separated by $599.12$~GHz, i.e., twice the $299.56$~GHz resonator FSR. For each state, two such strong soliton-crystal lines were selected and independently modulated by two LN MZMs, with a tunable auxiliary LD placed spectrally between them (Fig.~\ref{fig6}(c)). Because the two THz beat frequencies must sum to $599.12$~GHz and were separated by the $4.32$~GHz CH43/CH44 channel spacing, the generated carriers were approximately $297.40$~GHz (CH43) and $301.72$~GHz (CH44). These values are each $0.68$~GHz below the IEEE 802.15.3-2023 nominal centers of $298.08$ and $302.40$~GHz, respectively, while remaining inside the corresponding $4.32$~GHz channel bands~\cite{Protocol2023}. 

Independent PHY-frame sequences were applied to the two MZMs. The two MZM drive chains were not identical; the CH43 branch used an external RF amplifier to drive the MZM, whereas the CH44 branch employed a packaged MZM with an internal RF amplifier. The $12.10$~GHz LO signal was multiplied by 12 to $145.20$~GHz and applied to the subharmonic mixer (SHM, WR3.4SHM, Virginia Diodes, Inc.). Because the SHM operates using the second harmonic of the applied LO, the effective mixing frequency was $290.40$~GHz, corresponding to a 24-fold multiplication from the original LO. Consequently, the $297.40$- and $301.72$~GHz THz carriers were downconverted to IFs of $7.00$ and $11.32$~GHz, respectively.

Figure~\ref{fig6}(d) and~\ref{fig6}(e) show the downconverted electrical spectra for simultaneous dual-channel and single-channel operation, respectively. The architecture thus preserves a common optical-frequency reference while allowing the two channels to be modulated and recovered independently.
Each IF was converted to complex baseband by DDC and filtered with the same sixth-order Butterworth low-pass filter having a $2.16$~GHz cutoff. The magnitude of the complex baseband signal was then used for the preamble-based synchronization, optional FFE, hard decision, and decoding procedure described in Section~\ref{sec2}-B.

\subsection{Dual-Channel Transmission Results}

\begin{figure}[!t]
    \begin{center}
    \includegraphics[width=90mm]{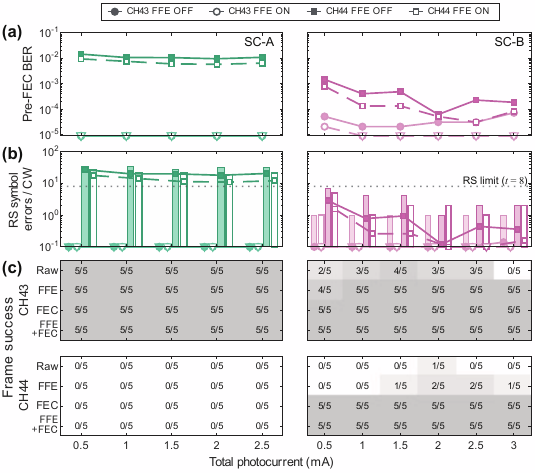}
    \end{center}
    \caption{Dual-channel transmission results for SC-A (left) and SC-B (right) as a function of total photocurrent, evaluated over five frames per condition. (a) Pre-FEC BER of CH43 and CH44 with FFE OFF and ON. Downward triangles indicate zero observed pre-FEC bit errors. (b) Pre-FEC RS byte-symbol errors per codeword; grouped bars show the maximum over all evaluated frames and codewords, overlaid lines show the arithmetic mean, and the dotted line denotes $t = 8$. (c) Number of successfully recovered frames out of five for CH43 (upper row) and CH44 (lower row) under raw, FFE-only, FEC-only, and FFE+FEC processing.}
    \label{fig7}
\end{figure}

Figure~\ref{fig7} summarizes dual-channel transmission over five evaluated frames per photocurrent, with SC-A on the left and SC-B on the right. As in Fig.~\ref{fig5}, the RS-error panels use grouped bars for the maximum byte-symbol errors per codeword and overlaid lines for the mean over all evaluated codewords; the dotted line denotes the RS(240,224) correction capability $t = 8$. The two soliton-crystal states have different optical power distributions and exhibited different channel-dependent error behavior. For SC-A, no pre-FEC errors were observed on CH43. On CH44, however, the pre-FEC BER remained on the order of $10^{-2}$ across the sweep, and even after FFE the maximum RS error count exceeded $t = 8$. Consequently, neither FEC-only nor FFE+FEC achieved complete frame recovery on CH44. For SC-B/CH43, the FFE reduced the pre-FEC errors, although one frame failure remained in FFE-only processing at the lowest photocurrent. FEC-only and FFE+FEC recovered all evaluated CH43 frames at every condition. Pre-FEC errors also remained on SC-B/CH44, but the maximum RS error count stayed within $t = 8$ and all evaluated frames were recovered after FEC. Thus, simultaneous dual-channel recovery depended on both the soliton state and channel, and SC-B maintained the residual codeword errors of both channels within the RS correction capability over the evaluated conditions.

\subsection{Single- versus Dual-Channel Characteristics}

All evaluated frames were recovered under single-channel operation with the same receiver DSP, whereas some simultaneous dual-channel conditions exhibited increased errors. Table~\ref{tab:dual_channel_spectral} therefore compares the transition from single-channel to simultaneous dual-channel operation from optical, electrical, and communication-performance viewpoints. $\Delta B_{\mathrm{opt}}$, $\Delta S_{\mathrm{PSD}}$, and $\varepsilon_{\Delta \mathrm{OE}}$ are reported as mean $\pm$ standard deviation over $0.5–2.0$ mA, while the inactive-band contrast is summarized by its minimum value $C_{\mathrm{inact, min}}$ over the same photocurrent range. The statistics were evaluated over $0.5–2.0$ mA, the common photocurrent range for which both single- and dual-channel measurements were available.

To represent the optical conditions that drive photomixing on each channel, we define an optical power-product metric $ B_{\mathrm{opt}}=P_{\mathrm{LD}}P_{\mathrm{SC,ch}}$, where $P_{\mathrm{LD}}$ is the LD optical power at the UTC-PD input and $P_{\mathrm{SC,ch}}$ is the power of the corresponding SC line. For two-wave photomixing, the RF photocurrent amplitude scales as $ i_{\mathrm{RF}} \propto 2R\sqrt{P_{\mathrm{LD}}P_{\mathrm{SC,ch}}}$, where $R$ is the UTC-PD responsivity. Under a fixed responsivity and load condition, the generated RF power therefore scales as $ P_{\mathrm{RF}} \propto P_{\mathrm{LD}}P_{\mathrm{SC,ch}}$.
Accordingly, the optical power-product change from single-channel to dual-channel operation was given as
\begin{equation}
\Delta B_{\mathrm{opt}} = 10 \log_{10} \frac{B_{\mathrm{opt,2ch}}}{B_{\mathrm{opt,1ch}}}.
\end{equation}
For the electrical-domain comparison, each ESA power spectrum was normalized by the resolution bandwidth (RBW) to obtain a PSD. All spectra used for the relative comparison were acquired with identical ESA settings. The evaluation bands were $4.84–9.16$~GHz for CH43 and $9.16–13.48$~GHz for CH44. For each channel, the measured peak was first located within $\pm 50$~MHz of the expected IF ($7.00$~GHz for CH43 and $11.32$~GHz for CH44). A $\pm 10$~MHz interval around that detected peak was excluded so that a narrow deterministic component did not dominate the band-level metric. The remaining PSD samples within the channel band were integrated in the linear domain and divided by the corresponding effective bandwidth to obtain the center-peak-excluded mean PSD.
\begin{equation}
\Delta S_{\mathrm{PSD}} = \overline{S_{\mathrm{PSD, 2ch}}}-\overline{S_{\mathrm{PSD, 1ch}}}.
\end{equation}

\begin{table}[t]
\caption{Single-channel to simultaneous dual-channel changes in the SC/MZM link.}
\label{tab:dual_channel_spectral}
\centering

\fontsize{8}{9.6}\selectfont
\setlength{\tabcolsep}{2.0pt}
\renewcommand{\arraystretch}{1.20}

\begin{tabular}{@{} c c c c c c @{}}
\hline

\textbf{State}
&
\textbf{Ch.}
&
\makecell[c]{$\boldsymbol{\Delta B_{\mathrm{opt}}}$ \textbf{(dB)}}
&
\makecell[c]{$\boldsymbol{\Delta S_{\mathrm{PSD}}}$ \textbf{(dB)}}
&
\makecell[c]{$\boldsymbol{\varepsilon_{\Delta \mathrm{OE}}}$ \textbf{(dB)}}
&
\makecell[c]{$\boldsymbol{C_{\mathrm{inact,min}}}$ \textbf{(dB)}}
\\[-1pt]

\hline

\multirow{2}{*}{SC-A}
& 43 &
$-2.89\,\pm\,0.24$ &
$-2.79\,\pm\,0.20$ &
$+0.10\,\pm\,0.25$ &
13.14
\\

& 44 &
$-3.45\,\pm\,0.52$ &
$-3.63\,\pm\,0.65$ &
$-0.18\,\pm\,0.28$ &
10.84
\\[3pt]

\multirow{2}{*}{SC-B}
& 43 &
$-4.37\,\pm\,0.25$ &
$-4.51\,\pm\,0.30$ &
$-0.14\,\pm\,0.30$ &
12.84
\\

& 44 &
$-2.36\,\pm\,0.29$ &
$-1.62\,\pm\,0.31$ &
$+0.74\,\pm\,0.32$ &
11.04
\\

\hline
\end{tabular}
\end{table}

The electrical spectral change on going from single-channel to simultaneous dual-channel operation was then expressed by $\Delta S_{\mathrm{PSD}}$, the difference between these center-peak-excluded mean PSD levels. To isolate the portion not accounted for by the optical power-product change, we further define
\begin{equation}
\varepsilon_{\Delta \mathrm{OE}}=\Delta S_{\mathrm{PSD}} - \Delta B_{\mathrm{opt}}.
\end{equation}
Thus, $\varepsilon_{\Delta \mathrm{OE}} \approx 0$ indicates that the measured electrical spectral-level change broadly tracks the optical power-product change. A substantially negative $\varepsilon_{\Delta \mathrm{OE}}$ would instead indicate an additional electrical decrease that cannot be explained by optical power redistribution alone.

For SC-A, the electrical spectral change closely tracked the optical power-product change on both channels: $\varepsilon_{\Delta \mathrm{OE}}$ was $+0.10 \pm 0.25$~dB for CH43 and $-0.18 \pm 0.28$~dB for CH44, both centered near $0$~dB. SC-B/CH43 similarly gave $-0.14 \pm 0.30$~dB. For SC-B/CH44, by contrast, $\varepsilon_{\Delta \mathrm{OE}}$ was $+0.74 \pm 0.32$~dB.
The positive SC-B/CH44 residual means that the measured electrical decrease was smaller than would be predicted from the optical power-product change alone. It should therefore not be interpreted as an additional dual-channel penalty. Rather, it indicates that the electrical spectrum is influenced not only by optical power allocation but also by channel-dependent factors such as the frequency response of the THz/IF link and changes in spectral shape.
To quantify the separation between an active channel and the opposite inactive band during single-channel operation, $C_{\mathrm{inact}}$ was defined as the difference between the center-peak-excluded active-band mean PSD and the inactive-band mean PSD. $C_{\mathrm{inact}}$ is used only as an inactive-band spectral-contrast metric and is not interpreted directly as a physical crosstalk ratio. Center-peak exclusion was applied only to the active channel:
\begin{equation}
C_{inact}=S_{\mathrm{act,excl}} - S_{\mathrm{inact}}.
\end{equation}

Table~\ref{tab:dual_channel_spectral} reports $C_{\mathrm{inact,min}}$, the minimum value over $0.5–2.0$~mA. $C_{\mathrm{inact,min}}$ exceeded $10.8$~dB for every evaluated state/channel combination, meaning that the active-band mean spectral level remained more than 10.8 dB above the corresponding inactive band. At a fixed channel, $C_{\mathrm{inact,min}}$ changed by at most $0.3$~dB between the two soliton states, even though the channel power balance changed considerably. Across channels, $C_{\mathrm{inact,min}}$ was about $2$~dB lower for CH44 ($10.84$ and $11.04$~dB) than for CH43 ($13.14$ and $12.84$~dB). However, because $C_{\mathrm{inact}}$ is an inactive-band spectral-contrast metric rather than a direct measure of physical crosstalk, these observations do not establish whether inter-channel leakage contributes to the channel-dependent behavior. Together with the absence of a large negative $\varepsilon_{\Delta \mathrm{OE}}$, they do not support attributing the observed state dependence to leakage alone. 
A useful conceptual expression for the RF power of channel ch is $P_{\mathrm{RF,ch}} \propto  P_{\mathrm{LD}} P_{\mathrm{SC,ch}} \lvert H_{\mathrm{link}}(f_{\mathrm{ch}})\rvert^2$, where $H_{\mathrm{link}}(f)$ represents the frequency-dependent end-to-end response from the electrical modulation drive to the IF output, including the RF drive chain, MZM, UTC-PD, THz path, receiver, and IF chain. The received electrical level is therefore set jointly by optical power allocation and the link response at the corresponding carrier frequency.
The SC-B power allocation may have partially compensated the frequency-dependent link response on the CH44 side. This observation suggests that optical channel-power allocation could be used to compensate part of the THz-link frequency response. 

The present experiment did not continuously sweep the optical power ratio to optimize such compensation, so it does not constitute a demonstration of optimized optical pre-emphasis. Likewise, the measurements do not prove that inter-channel leakage is absent. 
The optical/electrical spectral trends are consistent with the state dependence of the frame-recovery results in Fig.~\ref{fig7}, while the present measurements do not isolate a single mechanism as the sole cause of the communication-performance difference.

\section{Discussion and Comparison with Prior Work}
\label{sec5}

\begin{table*}[t]
\caption{Comparison with representative prior high-frequency communication demonstrations: \\
{\normalfont(a)} photonic mmWave/THz communication;
{\normalfont(b)} IEEE 802.15.3-related THz communication.}
\label{tab:prior_art}
\centering

\fontsize{5.2}{6.0}\selectfont
\setlength{\tabcolsep}{1.5pt}
\renewcommand{\arraystretch}{1.18}
\vspace{-8pt}

\makebox[\textwidth][l]{%
  {\fontsize{6.5}{6.5}\selectfont\bfseries (a)}%
}

\begin{tabularx}{\textwidth}{
L{1.80cm}
C{1.75cm}
C{1.45cm}
C{2.55cm}
C{3.15cm}
C{2.05cm}
C{0.8cm}
L{3.60cm}
}
\hline
\textbf{Ref.}
&
\textbf{Carrier / band}
&
\textbf{Modulation}
&
\textbf{Data rate (Gb/s)}
&
\textbf{Optical source}
&
\textbf{Optical modulator}
&
\textbf{Ch.}
&
\textbf{Transmission result}
\\
\hline

Jia~(2016)~\cite{jia2016}
&
375--450 GHz
&
16-QAM
&
20 /ch; 80 agg.
&
Coherent OFC
&
IQ modulator
&
4
&
BER \tablt 3.8\tabtimes 10\tabsup{-3} for all channels
\\

Liu~(2023)~\cite{WbandMRM}
&
86 GHz (W-band)
&
NRZ-OOK
&
10
&
On-chip dual-mode DFB
&
Si MRM(s)
&
1
&
BER approx. 10\tabsup{-7}; 40-tap FFE; approx. 3-dB SNR gain
\\

Tokizane~(2023)~\cite{THzmicrocomb_OOK}
&
560 GHz
&
OOK
&
2
&
SiN soliton microcomb
&
LiNbO\tabsub{3} IM
&
1
&
Q = 3.40 (FEC limit: 2.33)
\\

Fang~(2024)~\cite{Fang_THzmicrocomb}
&
300 GHz
&
16-QAM /32-QAM
&
up to 250
&
SIL Kerr-soliton microcomb
&
IQ modulator
&
1
&
\makecell[l]{
200 Gb/s below 7\% FEC threshold; \\ 250 Gb/s below 20\% FEC threshold
}

\\

Abac{\i}o\u{g}lu~(2025)~\cite{Protocol_channelization}
&
280-GHz band
&
32-QAM (1 ch.); 16-QAM (2 ch.)
&
\makecell[c]{200 (1 ch.); \\ 160 agg. (2 ch.)}
&
ECL data carrier + ECL LO(s)
&
MZM
&
1 / 2
&
EVM 7.5\% (1 ch.); 7.8\% (2 ch.)
\\

This work
&
\makecell[c]{
CH54 (1 ch.); \\ CH43/44 (2 ch.)
}
&
OOK
&
\makecell[c]{
5.75 (1 ch.);\\
2.87 /ch, 5.75 agg. (2 ch.)\tabsup{a}
}
&
\makecell[c]{
SiN multi-soliton microcomb (1 ch.); \\SiN soliton crystal + LD (2 ch.)
}

&
\makecell[c]{
Si MRM (1 ch.);\\
MZMs (2 ch.)
}
&
1 / 2
&
\makecell[l]{
Explicit RS decoding; up to\\12/12 (1 ch.), 5/5 (2 ch.) recovered
}

\\

\hline
\end{tabularx}

\vspace{5pt}

\makebox[\textwidth][l]{%
  {\fontsize{6.5}{6.5}\selectfont\bfseries (b)}%
}

\begin{tabularx}{\textwidth}{
L{1.50cm}
C{1.55cm}
C{1.55cm}
C{1.35cm}
C{2.10cm}
L{2.85cm}
C{1.50cm}
L{2.15cm}
L{2.50cm}
}
\hline
\textbf{Ref.}
&
\textbf{Standard}
&
\textbf{Carrier / channel}
&
\textbf{Modulation}
&
\textbf{Data rate (Gb/s)}
&
\textbf{Std-related implementation}
&
\textbf{PHY frame}
&
\textbf{FEC implementation}
&
\textbf{Reported performance}
\\
\hline

Chinni~(2018)~\cite{chinni2018}
&
IEEE 802.15.3d-2017
&
Ch69, approx. 280 GHz
&
16-QAM
&
100
&
Transmission within Ch69
&
No
&
No explicit FEC; threshold comparison
&
BER \tablt 10\tabsup{-6} (199-tap EQ);
\tablt 4\tabtimes 10\tabsup{-3} (23-tap EQ)
\\

Shehata~(2021)~\cite{3d_compliant}
&
IEEE 802.15.3d-2017
&
approx. 300 GHz
&
OOK / BPSK
&
1.44
&
Spectral-mask-compliant waveform
&
Experimental / nonstandard frame
&
None
&
Error-free at 1.44 Gb/s (reported)
\\

K\"{u}rner~(2024)~\cite{2023previous}
&
IEEE 802.15.3-2023
&
approx. 300 GHz
&
Not specified (16-QAM-capable modem)
&
1 net (TDD)
&
802.15.3-2023 TDD modem; PHY/MAC architecture; long RIFS
&
Implemented in modem
&
Not specified for TDD\tabsup{b}
&
1 Gb/s net over 150 m
\\

Abac{\i}o\u{g}lu~(2025)~\cite{Protocol_channelization}
&
IEEE 802.15.3d-2017
&
Ch68/69 (1 ch.); Ch66+67 (2 ch.)
&
32-QAM (1 ch.); 16-QAM (2 ch.)
&
200 (1 ch.); 160 agg. (2 ch.)
&
Channelization + spectral-mask verification
&
No standard PHY frame reported
&
No explicit FEC; BER compared with FEC limits
&
EVM 7.5\% (1 ch.); 7.8\% (2 ch.);
2-ch BER \tablt 10\tabsup{-4}
\\

This work
&
IEEE 802.15.3-2023-based
&
CH54 (1 ch.); CH43/44 (2 ch.)
&
OOK
&
\makecell[c]{
5.75 (1 ch.);\\
2.87 /ch, 5.75 agg. (2 ch.)\tabsup{a}
}
&
PHY framing, channel allocation, coding, and scrambling
&
Yes
&
RS(240,224), explicit encoding/decoding
&
\makecell[l]{
Explicit RS decoding; up to \\12/12 (1 ch.), 5/5 (2 ch.) recovered}
\\

\hline
\end{tabularx}

\vspace{2pt}

\begin{minipage}{0.99\textwidth}
\fontsize{5.2}{6.2}\selectfont
\tabsup{a} The PHY-SAP data rate is calculated as
\textit{R}\tabsub{PHY-SAP}
=
\textit{R}\tabsub{chip}(56/64)(224/240).
The chip rates are 7.04 Gchip/s for the single-channel link and
3.52 Gchip/s/ch for the dual-channel link.

\tabsup{b} FEC details are not specified for the IEEE 802.15.3-2023-compliant
TDD demonstration in~\cite{2023previous}.
The same work separately reports an FEC code rate of 0.87 for the
commercial FDD modem configuration. 
SIL: self-injection-locked; ECL: external-cavity laser; NRZ: non-return-to-zero; IM: intensity modulator; BPSK: binary phase-shift keying; TDD: time-division duplex; FDD: frequency-division duplex; EQ: equalization; RIFS: retransmission interframe space.

\end{minipage}

\end{table*}

The two transmitter configurations investigated here represent complementary, rather than competing, directions for photonic THz systems. The two configurations also occupy the same nominal spectral allocation: the $8.64$-GHz CH54 band corresponds to the combined $4.32$-GHz CH43 and CH44 bands, while the aggregate PHY-SAP rate is $5.75$~Gb/s in both cases. The single-channel Si-MRM link emphasizes photonic integration of the modulation function, whereas the soliton-crystal/MZM link emphasizes scalability toward simultaneous frequency-multiplexed transmission. In the single-channel configuration, one selected comb line was modulated by the Si MRM and a second line served as the optical reference for photomixing. Extension to simultaneous modulation of multiple comb lines would require co-design of the comb spacing and the resonant modulator, and was not pursued here. Across both links, FFE and FEC were treated as complementary functions: FFE was implemented as receiver-side DSP, whereas FEC was part of the transmitted PHY frame.
Prior photonic THz work has advanced along several complementary directions. High spectral efficiency and aggregate throughput have been pursued with coherent modulation and multichannel photonic generation, including 16-QAM transmission~\cite{jia2016}. Microcomb-based links have also demonstrated low-complexity OOK operation, including the $560$~GHz experiment~\cite{THzmicrocomb_OOK}. In parallel, integrated silicon MRM transmitters have been demonstrated in W-band wireless links together with receiver-side FFE\cite{WbandMRM}. As summarized in Table~\ref{tab:prior_art}(a), these studies establish the individual feasibility of microcomb THz generation, integrated silicon modulation, high-rate/multichannel transmission, and digital equalization. 

The present work targets their intersection with standard-oriented frame processing; the principal contribution is not the $5.75$~Gb/s rate itself, but the combination of microcomb-based THz generation, an integrated Si modulator in the single-channel link, and actual PHY-frame transmission and recovery on the same experimental platform.
Our previous native-FSR multi-soliton study established multi-soliton microcombs as photomixing sources for single-channel $300$~GHz transmission~\cite{THzmicrocomb_mantaro}. In contrast, the present work combines the multi-soliton source with an integrated Si MRM for PHY-frame transmission and further extends the microcomb-based architecture to simultaneous CH43/CH44 transmission using a soliton-crystal comb and a shared auxiliary LD. The present work also explicitly implements IEEE 802.15.3-2023-based PHY framing, RS decoding, and frame-level recovery.

A parallel line of research has focused on IEEE 802.15.3-related THz functionality. Reported demonstrations include use of the IEEE 802.15.3d channel plan~\cite{chinni2018}, generation and measurement of waveforms against the specified spectral mask~\cite{3d_compliant}, multichannel photonic transmission within the standard channelization~\cite{Protocol_channelization}, and a real-time PHY/MAC modem implementing IEEE 802.15.3-2023 functionality~\cite{2023previous}. Table~\ref{tab:prior_art}(b) compares these standard-oriented studies with the present photonic link. Here, a PHY frame referenced to IEEE 802.15.3-2023 is actually generated and transmitted, followed by frame synchronization, header verification, explicit RS-FEC decoding, and payload-integrity confirmation. The objective is therefore not to claim a fully standard-compliant modem, but to connect a microcomb-based photonic THz transmitter incorporating integrated photonic modulation with frame-level processing and verification derived from the standard.

The contrast between MS-A and MS-B directly illustrates the complementary roles of equalization and FEC. For MS-A, neither FFE-only nor FEC-only processing recovered any complete frame, whereas FFE+FEC recovered all $12$ evaluated frames at $3$ and $4$~mA; for MS-B, FEC alone was sufficient for complete recovery at $3–5$~mA. The FFE is therefore neither mandatory for successful reception in every tested condition nor part of the IEEE PHY specification. Its practical value is different; because the equalizer is trained from the standard-defined preamble, it introduces no additional training field or transmitted overhead, while reducing the errors presented to the RS decoder. The FFE can therefore enlarge the margin to the finite correction capability of RS(240,224) without changing the transmitted frame. In this sense, it acts as a receiver-side implementation option that mitigates deterministic waveform distortion and ISI before FEC, potentially trading digital equalization complexity against the analog-frequency-response requirements of an integrated photonic THz link.

The dual-channel experiment extends this frame-oriented approach beyond the integrated single-channel MRM link. Two strong soliton-crystal lines separated by $599.12$~GHz and a shared tunable auxiliary laser generated two independently modulated THz carriers within the CH43/CH44 channel plan. The two carriers were transmitted simultaneously and recovered as independent PHY frames, showing that a single microcomb state can serve as a common optical-frequency reference for frequency-multiplexed frame transmission. The two-channel transmitter used discrete LN MZMs, however, so a fully integrated multichannel modulator array remains a future step rather than a result demonstrated here.


\section{Conclusion}
\label{sec6}
Photonic THz transmission using an IEEE 802.15.3-2023-based THz-OOK PHY frame was demonstrated with two complementary transmitter configurations. The CH54 single-channel link combined a multi-soliton SiN microcomb with an integrated silicon MRM and operated at a PHY-SAP data rate of $5.75$~Gb/s; complete recovery of all $12$ evaluated frames was obtained at selected photocurrent conditions after explicit RS(240,224) decoding. The soliton-crystal/MZM link simultaneously transmitted CH43 and CH44 at $2.87$~Gb/s per channel ($5.75$~Gb/s aggregate), and for SC-B all evaluated frames of both channels were recovered after FEC over the measured photocurrent range. In addition to pre-FEC BER, the evaluation directly tracked the mean and maximum RS byte-symbol errors per codeword and the resulting post-FEC FER. These demonstrations show how microcomb-based and integrated-photonic THz technologies can be combined with standard-oriented PHY framing, explicit FEC decoding, and frame-level recovery, while providing complementary paths toward increased photonic integration and frequency-multiplexed operation.

\section*{Acknowledgment}
This work was supported by JST CRONOS Japan, Grant Number JPMJCS24N7, and JSPS KAKENHI Grant Number JP24K17624. R. Sugano acknowledges JST SPRING, Grant Number JPMJSP2123. The authors express their sincere gratitude to Dr.~Kawanishi and Mr.~Kumazaki for their help in this study.

\ifCLASSOPTIONcaptionsoff
  \newpage
\fi

\begin{IEEEbiographynophoto}{Ryo Sugano}
received the B.S. degree in Electronics and Electrical Engineering and the M.S. degree in Integrated Design Engineering from Keio University, Yokohama, Japan, in March 2021 and March 2023, respectively. He is currently pursuing a Ph.D. degree at Keio University. His research interests include SiN/Si heterogeneous photonic integration, broadband edge couplers for chip-to-chip optical coupling and microresonator-frequency-comb-based optical communications.
\end{IEEEbiographynophoto}
\begin{IEEEbiographynophoto}{Mantaro Imamura}
received a B.S. in Electronics and Electrical Engineering from Keio University, Yokohama, Japan, in March 2024, and an M.S. in Integrated Design Engineering from the same university in March 2026.
\end{IEEEbiographynophoto}

\begin{IEEEbiographynophoto}{Atsuro Shirasaki}
received the B.S. degree in Electronics and Electrical Engineering from Keio University, Yokohama, Japan, in March 2026.
\end{IEEEbiographynophoto}

\begin{IEEEbiographynophoto}{Soma Kogure}
received a B.S. in Electronics and Electrical Engineering from Keio University, Yokohama, Japan, in March 2021, and an M.S. in Integrated Design Engineering from the same university in September 2023.
\end{IEEEbiographynophoto}

\begin{IEEEbiographynophoto}{Shun Fujii}
received the B.S. degree in Electronics and Electrical Engineering from Keio University, Yokohama, Japan, in 2016, and the M.S. and Ph.D. degrees in Integrated Design Engineering from the same university in 2018 and 2020, respectively. After receiving his Ph.D., he joined the Quantum Optoelectronics Research Team, RIKEN Center for Advanced Photonics, Saitama, Japan, in October 2020. Since September 2022, he has been an Assistant Professor with the Department of Physics, Faculty of Science and Technology, Keio University. His research interests include optics and photonics of two-dimensional materials, ultrafast lasers, nonlinear optics, and their applications to micro- and nanoscale photonic structures such as high-Q microresonators. He also studies condensed matter physics from the perspective of optics and photonics. He received the JSPS Ikushi Prize in November 2020. He is a member of Optica, the Japan Society of Applied Physics, and the Laser Society of Japan.
\end{IEEEbiographynophoto}

\begin{IEEEbiographynophoto}{Takasumi Tanabe}
received the B.S. degree in Electronics and Electrical Engineering from Keio University, Yokohama, Japan, in March 2000, and the M.S. and Ph.D. degrees in Integrated Design Engineering from the same university in September 2001 and March 2004, respectively. From November 2002 to March 2004, he was a Research Associate of the 21st Century Center of Excellence (COE) Program in Optical and Electronic Device Technology for Access Networks at Keio University. He received a Certificate for Distinguished Activity as a Research Assistant from the Keio Information, Electronics, and Electrical Engineering Field COE. In April 2004, he joined NTT Basic Research Laboratories, NTT Corporation, Atsugi, Japan. In April 2010, he joined the Department of Electronics and Electrical Engineering, Keio University, where he is currently a Professor.

He received the Scientific American 50 Award in 2007 and the Young Scientists' Prize, the Commendation for Science and Technology by the Minister of Education, Culture, Sports, Science and Technology, in 2010. Dr.~Tanabe is a Fellow of Optica, a Senior Member of both IEEE and the Laser Society of Japan, and a member of SPIE, the Japan Society of Applied Physics, and IEICE. He is currently an Associate Editor of AIP Advances and Photonics Research and serves on the Optica Council. He has also served on committees for various international conferences, including as General Chair of CLEO:2022, Program Chair of CLEO:2020 and ALPS, and Vice Program Chair of ICNNQ.
\end{IEEEbiographynophoto}
\end{document}